\documentclass[11pt]{article}
\usepackage[a4paper,margin=2.3cm]{geometry}
\usepackage[T1]{fontenc}
\usepackage[utf8]{inputenc}
\usepackage{lmodern}
\usepackage{textcomp}
\usepackage{newunicodechar}
\newunicodechar{±}{\ensuremath{\pm}}
\newunicodechar{²}{\textsuperscript{2}}
\newunicodechar{µ}{\textmu{}}
\newunicodechar{·}{\ensuremath{\cdot}}
\newunicodechar{¹}{\textsuperscript{1}}
\newunicodechar{³}{\textsuperscript{3}}
\newunicodechar{×}{\ensuremath{\times}}
\newunicodechar{Σ}{\ensuremath{\Sigma}}
\newunicodechar{λ}{\ensuremath{\lambda}}
\newunicodechar{μ}{\ensuremath{\mu}}
\newunicodechar{ᵏ}{\textsuperscript{\textit{k}}}
\newunicodechar{ᵢ}{\textsubscript{\textit{i}}}
\newunicodechar{⁰}{\textsuperscript{0}}
\newunicodechar{⁴}{\textsuperscript{4}}
\newunicodechar{⁵}{\textsuperscript{5}}
\newunicodechar{⁶}{\textsuperscript{6}}
\newunicodechar{⁷}{\textsuperscript{7}}
\newunicodechar{⁸}{\textsuperscript{8}}
\newunicodechar{⁹}{\textsuperscript{9}}
\newunicodechar{⁻}{\textsuperscript{\ensuremath{-}}}
\newunicodechar{ⁿ}{\textsuperscript{\textit{n}}}
\newunicodechar{₀}{\textsubscript{0}}
\newunicodechar{₁}{\textsubscript{1}}
\newunicodechar{₂}{\textsubscript{2}}
\newunicodechar{ₖ}{\ensuremath{_{k}}}
\newunicodechar{ₙ}{\textsubscript{\textit{n}}}
\newunicodechar{ⱼ}{\textsubscript{\textit{j}}}
\newunicodechar{→}{\ensuremath{\rightarrow}}
\newunicodechar{⇐}{\ensuremath{\Leftarrow}}
\newunicodechar{⇒}{\ensuremath{\Rightarrow}}
\newunicodechar{∈}{\ensuremath{\in}}
\newunicodechar{∏}{\ensuremath{\prod}}
\newunicodechar{−}{\ensuremath{-}}
\newunicodechar{∘}{\ensuremath{\circ}}
\newunicodechar{∩}{\ensuremath{\cap}}
\newunicodechar{≈}{\ensuremath{\approx}}
\newunicodechar{≤}{\ensuremath{\leq}}
\newunicodechar{≥}{\ensuremath{\geq}}
\newunicodechar{≻}{\ensuremath{\succ}}
\newunicodechar{≽}{\ensuremath{\succcurlyeq}}
\newunicodechar{⟨}{\ensuremath{\langle}}
\newunicodechar{⟩}{\ensuremath{\rangle}}
\newunicodechar{₋}{\ensuremath{_{-}}}
\newunicodechar{ʳ}{\ensuremath{^{r}}}
\newunicodechar{ʲ}{\textsuperscript{j}}
\newunicodechar{θ}{\ensuremath{\theta}}
\newunicodechar{π}{\ensuremath{\pi}}
\newunicodechar{σ}{\ensuremath{\sigma}}
\newunicodechar{ᵃ}{\textsuperscript{a}}
\newunicodechar{ᵇ}{\textsuperscript{b}}
\newunicodechar{ᵈ}{\textsuperscript{d}}
\newunicodechar{ᵐ}{\textsuperscript{m}}
\newunicodechar{ᵣ}{\textsubscript{r}}
\newunicodechar{⁺}{\textsuperscript{+}}
\newunicodechar{₃}{\textsubscript{3}}
\newunicodechar{↦}{\ensuremath{\mapsto}}
\newunicodechar{∗}{\ensuremath{\ast}}
\newunicodechar{∧}{\ensuremath{\wedge}}
\newunicodechar{∨}{\ensuremath{\vee}}
\newunicodechar{≠}{\ensuremath{\neq}}
\newunicodechar{≡}{\ensuremath{\equiv}}
\newunicodechar{⊕}{\ensuremath{\oplus}}
\usepackage{amsmath,amssymb}
\usepackage{graphicx}
\usepackage{adjustbox}
\usepackage{longtable,booktabs,array,calc}
\usepackage[hidelinks]{hyperref}
\usepackage{microtype}
\providecommand{\tightlist}{\setlength{\itemsep}{0pt}\setlength{\parskip}{0pt}}
\makeatletter\@ifundefined{c@none}{}{}\makeatother

\title{The Threshold-Function Sequences: Relations, New Terms and Independent Checks}
\author{Tejaswi Gowda\\ \small Arizona State University, Tempe, Arizona 85287, USA\\ \small \texttt{tejaswi@asu.edu}}
\date{December 2026}
\begin{document}
\maketitle
\begin{abstract}
Ten OEIS sequences count threshold functions under different equivalences: all of them, those on exactly n variables, the self-dual ones, and their classes under complementing inputs (N), permuting and complementing inputs (NP), and also complementing the output (NPN). The recent count A000609(10) = 4,728,660,917,276,019,846,718 and the canonical count A000617(10) = 1,435,237,331,612 determine new terms in all ten. This paper sets out how the sequences are related, with a short proof for each relation, and tabulates all of them through n = 10 (n = 11 for the two self-dual sequences offset by one). Several relations are integrality conditions, so the new terms test the computation that produced them: A000615(10) must be divisible by 2¹⁰, A002077(11) by 2¹¹, and A000617(10) + A001532(10) must be even. All three hold. We also add the next term of A001530, the number of NPN-classes on exactly n variables, A001530(10) = 717,148,537,662, compare the exact values with the asymptotic formula 2·C(2ⁿ − 1, n), and report an independent recount that confirms A000609(10) and A000617(10) and counts A002078(10) and A001532(10) directly. Finally, a product formula over the symmetry blocks of canonical functions counts A109455, threshold functions up to permutations alone, the one sequence of the family that A000609 and A000617 do not determine. It reproduces every known term, including A109455(9), which was found by a different method, and gives A109455(10) = 1,383,231,257,042,476.


\end{abstract}

\section{Introduction}

A Boolean function f of n variables is a threshold function if there are real weights w₁, \ldots, wₙ and a threshold t such that f(x) = 1 exactly when w₁x₁ + \ldots{} + wₙxₙ ≥ t. Threshold functions are the functions computed by a single linear threshold unit, the perceptron of machine learning and the threshold gate of logic design. Their number, OEIS A000609, has been extended one term at a time: n = 6 in 1962 {[}2{]}, n = 7 in 1965 {[}3{]}, n = 8 in 1970 {[}4{]}, n = 9 in 2006 {[}5{]} and n = 10 in 2026 {[}6{]}.

Around A000609 sits a family of related counts. They count the functions that depend on all n variables, the self-dual functions, and classes of functions under three groups: complementing inputs (N), permuting and complementing inputs (NP), and NP together with complementing the output (NPN). In 2023, A. D. King added formulas to the OEIS that tie most of these to A000609 {[}7{]}, and in September 2026 J. Guillochon corrected A000617(9) and extended A109455 and A001529 {[}8, 9{]}. The family is therefore close to a single object seen through several groups, but its relations are spread over OEIS comments and older literature, and several have no written proof.

This paper does three things.

\begin{enumerate}
\def\labelenumi{\arabic{enumi}.}
\tightlist
\item
  It states each relation in the family and proves it (Section 3). The proofs are short; the point is to have them in one place, with the group actions made explicit.
\item
  It tabulates all ten sequences through n = 10, including the terms that follow from A000609(10) and A000617(10) {[}6{]} and were added to the OEIS between 2 and 6 December 2026 (Section 4).
\item
  It separates what is checked from what rests on formulas. Several relations force divisibility, so the new terms are a test of the computation that produced them (Section 5). Terms that rest on a formula alone are listed with the direct count that would confirm each.
\end{enumerate}

It also adds A001530(10), the number of NPN-classes on exactly ten variables (Section 6), records a correction to a published value (Section 7) and compares the exact values with the asymptotic formula proved in 2026 (Section 8).

\section{Definitions and notation}

All functions are maps \{0,1\}ⁿ → \{0,1\}. Variable xᵢ is \emph{essential} for f if changing xᵢ alone can change f(x). ``Functions of n or fewer variables'' means functions on \{0,1\}ⁿ, essential or not; ``exactly n'' means all n variables are essential. Throughout, T(n) = A000609(n) is the number of threshold functions of n or fewer variables and E(n) = A000615(n) the number of exactly n.

\textbf{Facts used below.} Each fact is classical {[}1{]}.

\begin{itemize}
\tightlist
\item
  (F1) A threshold function is \emph{unate}: in each essential variable it is either nondecreasing (positive weight) or nonincreasing (negative weight), never both. Weights can be chosen nonzero exactly on the essential variables.
\item
  (F2) Restricting a threshold function to its essential variables gives a threshold function; extending a threshold function by inessential variables, with weight 0, gives one too.
\item
  (F3) The weights can be perturbed so that w·x ≠ t for every x in \{0,1\}ⁿ, so f(x) = 1 exactly when w·x \textgreater{} t, with the same function.
\item
  (F4) The variables of a positive threshold function are totally preordered by strength: for each i and j, either f(x) ≥ f(x with xᵢ and xⱼ swapped) for all x with xᵢ = 1, xⱼ = 0, or the reverse.
\item
  (F5) The \emph{Chow parameter} of xᵢ in f is the number of true points of f with xᵢ = 1 minus the number with xᵢ = 0. It is 0 when xᵢ is inessential, and positive when f is positive and xᵢ is essential. By Chow's theorem {[}16{]}, a threshold function is determined, among all Boolean functions, by its number of true points and its n Chow parameters.
\end{itemize}

\textbf{Operations.} For a in \{0,1\}ⁿ, complementing inputs sends f to fᵃ(x) = f(x ⊕ a). A permutation π of the variables sends f to f∘π. Output complementation sends f to ¬f.~The \emph{dual} of f is fᵈ(x) = ¬f(¬x), and f is \emph{self-dual} if fᵈ = f.~All of these operations map threshold functions to threshold functions and preserve the set of essential variables.

\textbf{Classes.} N-classes are orbits under input complementation, NP-classes orbits under the hyperoctahedral group of input complementations and permutations, and NPN-classes orbits under that group together with output complementation. A threshold function is \emph{positive} if all its weights can be taken nonnegative, and \emph{canonical} if it is positive and its variables are in nonincreasing order of strength (F4).

\textbf{The ten sequences.} Names as in the OEIS {[}9{]}; ``≤ n'' means n or fewer variables.

\begin{longtable}[]{@{}
  >{\raggedright\arraybackslash}p{(\columnwidth - 4\tabcolsep) * \real{0.3333}}
  >{\raggedright\arraybackslash}p{(\columnwidth - 4\tabcolsep) * \real{0.3333}}
  >{\raggedright\arraybackslash}p{(\columnwidth - 4\tabcolsep) * \real{0.3333}}@{}}
\toprule\noalign{}
\begin{minipage}[b]{\linewidth}\raggedright
Sequence
\end{minipage} & \begin{minipage}[b]{\linewidth}\raggedright
Counts
\end{minipage} & \begin{minipage}[b]{\linewidth}\raggedright
Offset
\end{minipage} \\
\midrule\noalign{}
\endhead
\bottomrule\noalign{}
\endlastfoot
A000609 & threshold functions, ≤ n & 0 \\
A000615 & threshold functions, exactly n & 0 \\
A002078 & N-classes, ≤ n & 0 \\
A002079 & N-classes, exactly n & 0 \\
A000617 & NP-classes, ≤ n & 0 \\
A000619 & NP-classes, exactly n & 0 \\
A001529 & NPN-classes, ≤ n & 0 \\
A002080 & N-classes of self-dual threshold functions, ≤ n & 1 \\
A002077 & N-classes of self-dual threshold functions, exactly n & 1 \\
A116986 & the sequence b with 2·(b ∗ b) = A000609 (∗ = convolution) & 0 \\
\end{longtable}

Two more enter the relations: A001532, NP-classes of self-dual threshold functions (≤ n), and A109455, classes under permutations alone.

\section{The relations, with proofs}

Every sequence in the family is determined by two of them, A000609 and A000617, together with A001532 for the NPN count. The relations below are known (most were added to the OEIS by A. D. King in 2023 {[}7{]}, and Proposition 6 by J. Guillochon in 2026 {[}8{]}); Propositions 7 and 8 appear to be new.

\begin{figure}[ht]\centering
\includegraphics[width=\linewidth]{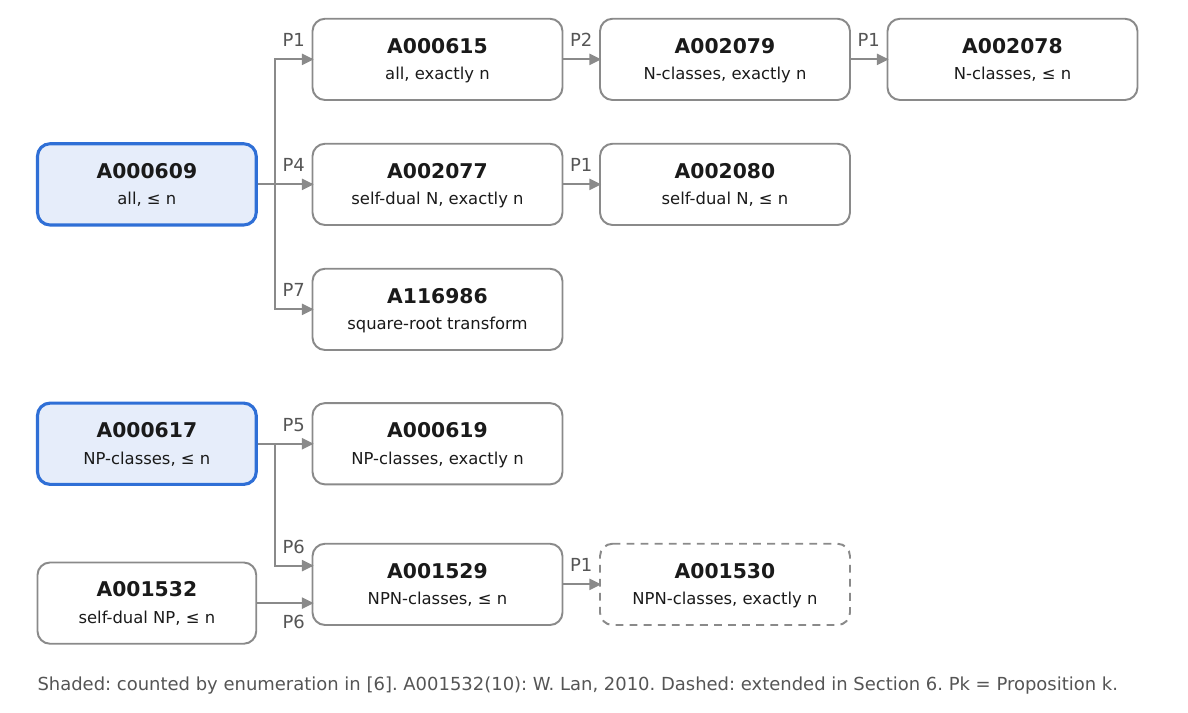}
\caption{How the sequences determine one another. A000609 and A000617, counted in [6], and the one outside term A001532 give every other sequence; an arrow labelled P$k$ is Proposition $k$.}
\label{fig:family}
\end{figure}

The map reads left to right. A000609 alone gives the six sequences in the top three rows; A000617, with the one outside term A001532, gives the NP and NPN rows.

\textbf{Proposition 1 (splitting by essential variables).} For n ≥ 0,

\begin{gather*}
A000609(n) = \sum_{k=0}^{n} \binom{n}{k} A000615(k),\\
A002078(n) = \sum_{k=0}^{n} \binom{n}{k} A002079(k),\\
A000617(n) = \sum_{k=0}^{n} A000619(k)
\end{gather*}

and for n ≥ 1, A002080(n) = Σ C(n,k) A002077(k), the sum over k = 1, \ldots, n.

\emph{Proof.} Group the functions by their set S of essential variables. By (F2), threshold functions with essential set S correspond one to one with threshold functions of exactly \textbar S\textbar{} variables, and there are C(n,k) sets of size k. Input complementation and duality preserve the essential set and commute with restriction to it, which gives the N-class and self-dual versions. A permutation can move S to any set of the same size, so NP-classes are split by \textbar S\textbar{} alone, with no binomial factor. \hfill$\square$

\textbf{Proposition 2 (the N-action is free on essential variables).} A000615(k) = 2ᵏ · A002079(k), and the number of self-dual threshold functions of exactly k variables is 2ᵏ · A002077(k).

\emph{Proof.} Let f depend on all k variables and suppose fᵃ = f for some a ≠ 0. Pick i with aᵢ = 1. Complementing xᵢ reverses the direction in which f depends on xᵢ, so f would be both nondecreasing and nonincreasing in xᵢ, contradicting (F1). So every N-orbit has 2ᵏ elements. Input complementation commutes with duality, (fᵃ)ᵈ = (fᵈ)ᵃ, so it maps self-dual functions to self-dual functions, and the same count applies. \hfill$\square$

\textbf{Proposition 3 (positive representatives and the binomial mean).} Each N-class of threshold functions contains exactly one positive function, so A002078(n) is the number of positive threshold functions of n or fewer variables. Moreover

\begin{gather*}
2^{n} A002078(n) = \sum_{k=0}^{n} \binom{n}{k} A000609(k).
\end{gather*}

\emph{Proof.} Complementing the inputs whose weights are negative makes all weights nonnegative; by Proposition 2 no other element of the orbit is positive. For the identity, substitute Proposition 1 and Proposition 2 into the right side: it equals Σⱼ C(n,j) 2ʲ A002079(j) Σₖ C(n−j, k−j) = Σⱼ C(n,j) 2ʲ · 2ⁿ⁻ʲ A002079(j) = 2ⁿ A002078(n). \hfill$\square$

This confirms J. W. Layman's 2003 observation that A002078 is the binomial mean of A000609 {[}9{]}.

\textbf{Proposition 4 (the self-dual lift).} Threshold functions of n or fewer variables correspond one to one with self-dual threshold functions of n + 1 or fewer variables, by f ↦ g, where g(x, y) = f(x) when y = 1 and g(x, y) = fᵈ(x) when y = 0. Consequently

\begin{gather*}
A000609(n-1) = \sum_{k=1}^{n} \binom{n}{k} 2^{k} A002077(k),\\
A002080(n) = 2^{-n} \sum_{k=1}^{n} \binom{n}{k} A000609(k-1).
\end{gather*}

\emph{Proof.} g is self-dual: ¬g(¬x, 0) = ¬fᵈ(¬x) = f(x) = g(x, 1). The map is injective because f = g(·, 1), and surjective because a self-dual g is fixed by its restriction to y = 1, which is a threshold function. It remains to show g is a threshold function. By (F3) write f(x) = {[}w·x \textgreater{} θ{]} with no vertex on the hyperplane, and let W = w₁ + \ldots{} + wₙ. Then fᵈ(x) = {[}w·x \textgreater{} W − θ{]}, again with no vertex on the hyperplane. With c = W − 2θ, the function {[}w·x + c·y \textgreater{} W − θ{]} equals f when y = 1 and fᵈ when y = 0, so it is g. The first identity follows from Proposition 1 and Proposition 2 applied to the self-dual functions of n variables, of which there are A000609(n − 1), noting that no constant function is self-dual, so the k = 0 term is absent. The second follows from Proposition 1 in the same way as Proposition 3. \hfill$\square$

\textbf{Proposition 5 (canonical representatives).} Each NP-class of threshold functions contains exactly one canonical function, so A000617(n) is the number of canonical threshold functions of n or fewer variables, and A000619(n) = A000617(n) − A000617(n − 1).

\emph{Proof.} The positive functions in an NP-class form one orbit under permutations: if f and (fᵃ)∘π are both positive, then a is zero on the essential variables by Proposition 2, so the second is f∘π. By (F4) some permutation puts the variables in nonincreasing order of strength, and variables of equal strength can be exchanged without changing f, so the sorted function is unique. The difference formula is Proposition 1 for NP-classes. \hfill$\square$

\textbf{Proposition 6 (output complementation).} For n ≥ 1, A001529(n) = (A000617(n) + A001532(n))/2.

\emph{Proof.} Output complementation acts on NP-classes as an involution C ↦ ¬C, and NPN-classes are its orbits, so by Burnside's lemma their number is half the number of NP-classes plus half the number of fixed classes. Let f be the canonical function of C. Then ¬f(x) = fᵈ(¬x), so ¬C contains fᵈ. The dual of a positive function is positive, and duality preserves the strength order: if xᵢ is at least as strong as xⱼ in f, then for every assignment u of the other variables, fᵈ(1, 0, u) = ¬f(0, 1, ¬u) ≥ ¬f(1, 0, ¬u) = fᵈ(0, 1, u). So fᵈ is the canonical function of ¬C, and C is fixed exactly when f = fᵈ. Complementing and permuting inputs commute with duality, so a class contains a self-dual function only if all its members are self-dual; the fixed classes are the NP-classes of self-dual threshold functions, counted by A001532(n). \hfill$\square$

\textbf{Proposition 7 (A116986 is integral).} Let b be the power series with b(0) = 1 and 2·(b ∗ b) = A000609, that is, b(x)² = A(x)/2, where A(x) = Σ A000609(n) xⁿ. Then every coefficient of b is an integer.

\emph{Proof.} Write N(k) = A002079(k). By Propositions 1 and 2 and Σₙ C(n,k) xⁿ = xᵏ/(1 − x)ᵏ⁺¹,

\begin{gather*}
\frac{A(x)}{2} = \sum_{k \ge 0} \frac{2^{k-1} N(k)\, x^{k}}{(1-x)^{k+1}} = \frac{1}{(1-x)^{2}} \bigl(1 + 4z\bigr),\\
z = \sum_{k \ge 2} \frac{2^{k-3} N(k)\, x^{k}}{(1-x)^{k-1}}
\end{gather*}

because the k = 0 and k = 1 terms (N(0) = 2, N(1) = 1) sum to 1/(1 − x)². Since N(2) = 2, every coefficient of z is an integer, and z has no constant term. The binomial series (1 + 4z)\textsuperscript{1/2} = Σ C(1/2, m) 4ᵐ zᵐ has integer coefficients, because C(1/2, m) 4ᵐ = (−1)ᵐ⁻¹ · 2 · Cat(m − 1) for m ≥ 1. So b(x) = (1 − x)⁻¹ (1 + 4z)\textsuperscript{1/2} has integer coefficients. \hfill$\square$

The proof uses only the first three terms of A002079, so it says nothing about threshold functions beyond n = 2; A116986 is a transform of A000609 rather than a count. Computing b this way reproduces every published term and gives A116986(9) and A116986(10).

\textbf{Permutation classes.} A109455 counts threshold functions up to permutations of the variables alone. It is the one sequence of the family not determined by A000609 and A000617. J. Guillochon's formula {[}8{]} counts it by Burnside's lemma: a(n) = (1/n!) Σ F(σ) over σ in Sₙ, where F(σ) is the number of threshold functions on the grid \{0, \ldots, $\ell$₁\} × \ldots{} × \{0, \ldots, $\ell$ₖ\} and $\ell$₁, \ldots, $\ell$ₖ are the cycle lengths of σ. Proposition 8 gives a second formula, a sum over canonical functions that needs no grids.

Call two variables of f \emph{symmetric} if exchanging them leaves f unchanged. This is an equivalence relation for any Boolean function, since (i k) = (i j)(j k)(i j); its classes are the \emph{symmetry blocks} of f.

\textbf{Proposition 8 (permutation classes).} Let f be a canonical threshold function whose essential variables fall into symmetry blocks of sizes s₁, \ldots, sᵣ. Then the NP-class of f is the union of exactly (s₁ + 1)(s₂ + 1)$\cdots$(sᵣ + 1) classes under permutations of the variables. Consequently

\begin{gather*}
A109455(n) = \sum_{f} \prod_{i=1}^{r(f)} \bigl(s_i(f) + 1\bigr)
\end{gather*}

the sum over the A000617(n) canonical threshold functions of n or fewer variables.

\emph{Proof.} Every member of the NP-class of f has the form fᵃ∘π, which lies in the permutation class of fᵃ. Complementing an inessential variable does not change f, so only the restriction of a to the set E of essential variables matters. For a permutation σ, (fᵇ∘σ)(x) = f(σx ⊕ b) = (f∘σ)\textsuperscript{σ⁻¹b}(x). Suppose fᵃ and fᵇ lie in one permutation class, fᵃ = fᵇ∘σ. Then f∘σ = f\textsuperscript{a~⊕~σ⁻¹b}. Both f∘σ and f are positive, and an N-class contains only one positive function (Proposition 3), so f∘σ = f.~Then f\textsuperscript{a~⊕~σ⁻¹b} = f, which forces a = σ⁻¹b on E as in the proof of Proposition 2. Conversely, every symmetry σ of f maps fᵇ to f\textsuperscript{σ⁻¹b} (a symmetry permutes E, so this is an action on \{0,1\}\textsuperscript{E}). So the permutation classes in the NP-class of f correspond to the orbits of the symmetry group of f on \{0,1\}\textsuperscript{E}.

That group is the product of the symmetric groups on the symmetry blocks. A symmetry permutes the Chow parameters of f, so it maps each variable to one with the same Chow parameter. Conversely, if two variables have equal Chow parameters, exchanging them gives a threshold function with the same Chow parameters as f, which equals f by Chow's theorem (F5). So the blocks are the classes of equal Chow parameter, and every permutation within a block is a symmetry. An orbit of a product of symmetric groups on \{0,1\}\textsuperscript{E} is determined by how many coordinates equal 1 in each block: sᵢ + 1 choices for a block of size sᵢ. Inessential variables have Chow parameter 0 and essential ones do not, so no block mixes the two. \hfill$\square$

The two formulas are independent: Guillochon's needs threshold functions on grids for every cycle type, and Proposition 8 needs only the canonical functions and their Chow parameters. Applied to the 993,061,484 canonical functions of nine variables released with {[}6{]}, Proposition 8 gives A109455(9) = 448,764,716,674, which is Guillochon's value. It reproduces every earlier term as well.

\section{The values}

Tables 1 to 3 give every sequence in the family through n = 10, and the two self-dual sequences through n = 11. Terms in bold were added to the OEIS between 2 and 6 December 2026 {[}9{]}. A000609(10) and A000617(10) were computed in {[}6{]}; every other bold term follows from them by Propositions 1 to 6, with A001532(10) = 52,980,624 (W. Lan, 2010 {[}9{]}, confirmed by the recount of {[}15{]}) for A001529(10). All other terms are as published.

\textbf{Table 1.} Threshold functions and their N-classes.

\begin{center}\scriptsize\setlength{\tabcolsep}{4pt}
\begin{adjustbox}{max width=\linewidth}\begin{tabular}{@{}rrrrr@{}}
\toprule
\textbf{n} & \textbf{A000609} & \textbf{A000615} & \textbf{A002078} & \textbf{A002079} \\
\midrule
0 & 2 & 2 & 2 & 2 \\
1 & 4 & 2 & 3 & 1 \\
2 & 14 & 8 & 6 & 2 \\
3 & 104 & 72 & 20 & 9 \\
4 & 1,882 & 1,536 & 150 & 96 \\
5 & 94,572 & 86,080 & 3,287 & 2,690 \\
6 & 15,028,134 & 14,487,040 & 244,158 & 226,360 \\
7 & 8,378,070,864 & 8,274,797,440 & 66,291,591 & 64,646,855 \\
8 & 17,561,539,552,946 & 17,494,930,604,032 & 68,863,243,522 & 68,339,572,672 \\
9 & 144,130,531,453,121,108 & \textbf{143,972,777,957,019,648} & \textbf{281,814,234,754,247} & \textbf{281,196,831,947,304} \\
10 & \textbf{4,728,660,917,276,019,846,718} & \textbf{4,727,220,401,228,532,473,856} & \textbf{4,619,241,224,480,839,446} & \textbf{4,616,426,173,074,738,744} \\
\bottomrule
\end{tabular}\end{adjustbox}
\end{center}

\textbf{Table 2.} NP- and NPN-classes. The last column is A001530; its term for n = 10 is new (Section 6).

\begin{center}\scriptsize\setlength{\tabcolsep}{4pt}
\begin{adjustbox}{max width=\linewidth}\begin{tabular}{@{}rrrrr@{}}
\toprule
\textbf{n} & \textbf{A000617} & \textbf{A000619} & \textbf{A001529} & \textbf{NPN, exactly n (A001530)} \\
\midrule
0 & 2 & 2 & 1 & 1 \\
1 & 3 & 1 & 2 & 1 \\
2 & 5 & 2 & 3 & 1 \\
3 & 10 & 5 & 6 & 3 \\
4 & 27 & 17 & 15 & 9 \\
5 & 119 & 92 & 63 & 48 \\
6 & 1,113 & 994 & 567 & 504 \\
7 & 29,375 & 28,262 & 14,755 & 14,188 \\
8 & 2,730,166 & 2,700,791 & 1,366,318 & 1,351,563 \\
9 & 993,061,484 & 990,331,318 & 496,618,456 & 495,252,138 \\
10 & \textbf{1,435,237,331,612} & \textbf{1,434,244,270,128} & \textbf{717,645,156,118} & 717,148,537,662 \\
\bottomrule
\end{tabular}\end{adjustbox}
\end{center}

\textbf{Table 3.} N-classes of self-dual threshold functions (offset 1).

\begin{center}\scriptsize\setlength{\tabcolsep}{4pt}
\begin{adjustbox}{max width=\linewidth}\begin{tabular}{@{}rrr@{}}
\toprule
\textbf{n} & \textbf{A002080} & \textbf{A002077} \\
\midrule
1 & 1 & 1 \\
2 & 2 & 0 \\
3 & 4 & 1 \\
4 & 12 & 4 \\
5 & 81 & 46 \\
6 & 1,684 & 1,322 \\
7 & 122,921 & 112,519 \\
8 & 33,207,256 & 32,267,168 \\
9 & 34,448,225,389 & 34,153,652,752 \\
10 & \textbf{140,924,341,489,818} & \textbf{140,581,339,147,276} \\
11 & \textbf{2,309,691,074,411,164,632} & \textbf{2,308,142,795,867,795,734} \\
\bottomrule
\end{tabular}\end{adjustbox}
\end{center}

The transform A116986 (Proposition 7) has new terms A116986(9) = 36,028,238,212,717,315 and A116986(10) = 1,182,129,187,865,938,009,881. Proposition 8 gives the new term A109455(10) = 1,383,231,257,042,476, the only term in this paper that needed a new computation rather than a formula.

\section{What is checked, and what rests on formulas}

The relations hold on every published term: computing each sequence from A000609, A000617 and A001532 by Propositions 1 to 7 reproduces all OEIS terms for n ≤ 9 (n ≤ 8 for A116986) with no exception. The script that does this, family.py, is described in Section 10.

\textbf{Divisibility tests of the new counts.} Propositions 2 and 4 force congruences that a wrong count would have to satisfy by chance.

\begin{itemize}
\tightlist
\item
  A000615(10) = 2¹⁰ · A002079(10) requires A000609(10) ≡ 574 (mod 1024), given the earlier terms.
\item
  A000609(10) = Σ C(11,k) 2ᵏ A002077(k) over k = 1, \ldots, 11 requires A000609(10) ≡ 1598 (mod 2048). This implies the first condition.
\item
  Proposition 6 requires A000617(10) + A001532(10) to be even.
\end{itemize}

The computed values satisfy all three. An error in A000609(10) that left its residues random would pass with probability about 1 in 2,048, and an error in A000617(10) with probability 1/2. Proposition 7 gives no test, because it holds for any sequence of this form.

\textbf{What these tests can and cannot see.} They catch arithmetic and aggregation slips, and an error in a single function. They are weak against the errors an enumeration of canonical representatives actually makes, which come in whole classes. Input negation acts freely on functions with n essential variables, so a missed or doubled negation orbit at n = 10 moves A000609(10) by exactly 1024. The mod 2048 test detects that only when the number of such orbits is odd. A missed NP-class moves it by 1024 · 10!/\textbar Stab\textbar, almost always an even number of orbits, and passes the test. The parity test on A000617(10) + A001532(10) is blind in the same way. The self-dual identity of {[}6{]}, where the self-dual part of the n = 10 count equals A000609(9) to all 18 digits, is a stronger check, but it covers only the self-dual slice, about 0.003\% of the total. The remaining 99.997\% is covered by the independent recount described below, which reproduces the count exactly.

\textbf{Terms and their direct checks.} The table lists the terms that rested on a single computation or on a formula alone, what each depends on, and the direct count that confirms it or would.

\begin{longtable}[]{@{}
  >{\raggedright\arraybackslash}p{(\columnwidth - 6\tabcolsep) * \real{0.2500}}
  >{\raggedright\arraybackslash}p{(\columnwidth - 6\tabcolsep) * \real{0.2500}}
  >{\raggedright\arraybackslash}p{(\columnwidth - 6\tabcolsep) * \real{0.2500}}
  >{\raggedright\arraybackslash}p{(\columnwidth - 6\tabcolsep) * \real{0.2500}}@{}}
\toprule\noalign{}
\begin{minipage}[b]{\linewidth}\raggedright
Term
\end{minipage} & \begin{minipage}[b]{\linewidth}\raggedright
Rests on
\end{minipage} & \begin{minipage}[b]{\linewidth}\raggedright
Direct check
\end{minipage} & \begin{minipage}[b]{\linewidth}\raggedright
Status
\end{minipage} \\
\midrule\noalign{}
\endhead
\bottomrule\noalign{}
\endlastfoot
A000609(10), A000617(10) & two independent enumerations {[}6, 15{]} & recount by a second recursion that splits on the strongest variable and shares no code with {[}6{]}; rerun of a fixed 1\% sample without pruning & recount done, exact agreement {[}15{]}; 1\% rerun queued \\
A001532(10) = 52,980,624 & W. Lan (2010); method not published {[}9{]} & count the self-dual canonical functions in the n = 10 recount & done: 52,980,624 {[}15{]} \\
A001529(10) & A000617(10) and A001532(10), by Proposition 6 & count NPN-classes directly in the n = 10 enumeration & both inputs now independently confirmed; a direct NPN count is not done \\
A109455(9) = 448,764,716,674 & J. Guillochon (2026) {[}8{]} & Proposition 8 on the released level-9 functions, an independent method & done: same value (Proposition 8) \\
A000617(9) = 993,061,484 & N. Tautenhahn (2008) {[}10{]}, corrected in the OEIS by J. Guillochon {[}8{]} & reproduced by the level-9 enumeration of {[}6{]}, and re-checked from scratch by the recount {[}15{]} & done \\
A109455(n), n ≤ 8 & J. Guillochon (2026) {[}8{]} & reproduced from stored levels in {[}6{]}; n = 6 also by Burnside over all 15,028,134 functions & done \\
\end{longtable}

\textbf{The recount.} The second recursion planned in {[}6{]} has now run {[}15{]}. It builds each canonical function from its cofactors on the strongest variable instead of the weakest, so it tests different candidate pairs, and it shares no code with the enumeration of {[}6{]}: its own index, pruning and exact LP, its own certificate checks, and orbit sizes from Chow parameters. On 8 December 2026 it reproduced A000617(10) = 1,435,237,331,612 and A000609(10) = 4,728,660,917,276,019,846,718 exactly, with no unresolved candidate pair. It also counted 4,619,241,224,480,839,446 labelled positive threshold functions, the value of A002078(10) given by Proposition 3, and 52,980,624 NP-classes of self-dual threshold functions, confirming Lan's A001532(10). The bold A001529(10) term therefore rests only on independently confirmed counts.

\section{NPN-classes on exactly n variables (A001530)}

The family has ``n or fewer'' and ``exactly n'' versions of every count, the NPN ones being A001529 and A001530; the OEIS gives A001530 through n = 8 from Muroga's tables {[}1, 9{]}, and a(9) = 495,252,138 was added by J. Guillochon in September 2026 {[}8{]}. Output complementation preserves the essential set, so Proposition 1 applies to NPN-classes, and the number of NPN-classes of threshold functions of exactly n variables is

\begin{gather*}
A001530(n) = A001529(n) - A001529(n-1) \quad (n \ge 1),\\
A001530(0) = 1.
\end{gather*}

Its terms for n = 0, \ldots, 10 are

\begin{quote}
1, 1, 1, 3, 9, 48, 504, 14188, 1351563, 495252138, 717148537662.
\end{quote}

The same argument as Proposition 6, restricted to functions of exactly n variables, gives it as (A000619(n) + A003184(n))/2 for n ≥ 1, where A003184 counts NP-classes of self-dual threshold functions of exactly n variables; this agrees with the differences above. Small cases are easy to confirm by hand: for n = 2 the only class is that of x₁ ∧ x₂ (with x₁ ∨ x₂ = ¬(¬x₁ ∧ ¬x₂) in the same class), and for n = 3 the three classes are those of x₁ ∧ x₂ ∧ x₃, x₁ ∧ (x₂ ∨ x₃) and the majority function.

The term for n = 9 agrees with Guillochon's value {[}8{]}, and the term for n = 10 is new. The term for n = 10 inherits the status of A001529(10) in Section 5: both of its inputs are independently confirmed.

\section{Corrections}

\textbf{A109455(6).} The table of threshold-function counts in TAOCP Volume 4A, Section 7.1.1 {[}11{]}, gives 590,440 for the number of threshold functions of six variables up to permutation. The correct value is 38,456. J. Guillochon corrected the OEIS entry in September 2026 {[}8{]}, and {[}6{]} confirms it twice: from the stored level of canonical functions, and by Burnside's lemma over all 15,028,134 threshold functions of six variables, counting the functions fixed by one permutation of each cycle type, with zero remainder. The value is on page 79 of {[}11{]}, in its table of Boolean function counts, and it was the term of A109455 that Knuth entered in the OEIS in 2005 {[}9{]}. Knuth's current errata list for Volume 4A {[}17{]} does not correct it.

\textbf{Earlier corrections in the family.} Cross-checks of this kind have corrected the family before: A002080(7) was corrected by A. D. King in 2023, and A000617(9) by J. Guillochon in 2026 {[}9{]}. Every published term now satisfies Propositions 1 to 6 (Section 5), so no further discrepancy is known.

\section{Exact values against the asymptotics}

The asymptotic regime is still far away at n = 10. Zuev showed that log₂ A000609(n) \textasciitilde{} n² {[}12{]}, Irmatov gave finer asymptotics {[}13{]}, and in 2026 Xie proved that A000609(n) = 2·C(2ⁿ − 1, n)(1 + o(1)) with an explicit error term {[}14{]}. The exact values sit well below that formula: 2·C(2ⁿ − 1, n) is larger by a factor of 45 at n = 8, 85 at n = 9 and 140 at n = 10.

Figure 2 shows the factor for n = 1 to 10. It is below 1 for n ≤ 3, crosses 1 between n = 3 and n = 4, and is still rising at n = 10, although its growth per step has fallen from 2.5 at n = 5 to 1.65 at n = 10. Since the factor must tend to 1, it has a maximum somewhere beyond n = 10; the exact values do not yet say where. Likewise log₂ A000609(n)/n² has its minimum, 0.661, at n = 5 and reaches only 0.720 at n = 10, on its way to 1.

\begin{figure}[ht]\centering
\includegraphics[width=0.85\linewidth]{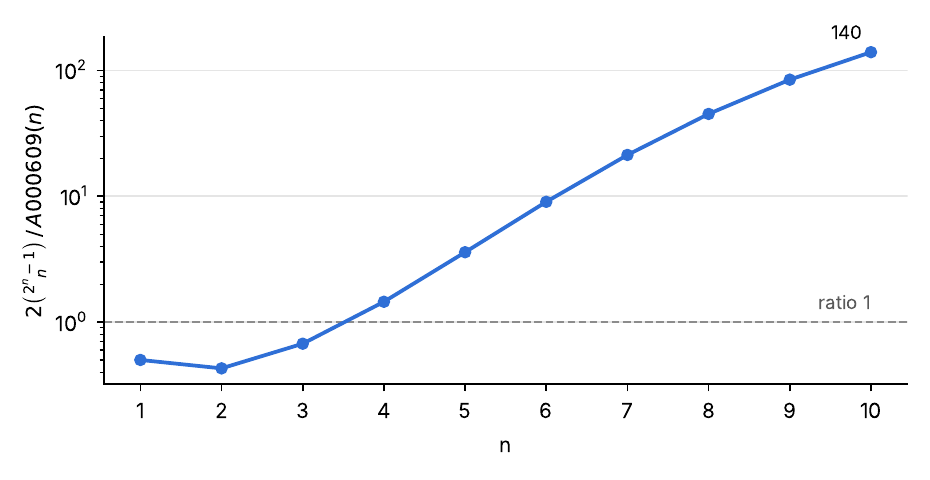}
\caption{The leading asymptotic term $2\binom{2^n-1}{n}$ divided by the exact count A000609$(n)$, for $n = 1, \dots, 10$ (log scale). At $n = 10$ it is still 140 times too large.}
\label{fig:ratio}
\end{figure}

\section{Open problems}

\begin{enumerate}
\def\labelenumi{\arabic{enumi}.}
\tightlist
\item
  \textbf{n = 11.} A000609(11) is about 6 × 10²⁶ by the trend of Table 1. By Propositions 1 to 6, A000609(11), A000617(11) and A001532(11) would give the next term of every sequence in the family, and A000609(11) alone would give A002077(12) and A002080(12). Listing the functions one by one is out of reach; a method that counts branches of the search without listing them is needed {[}6{]}.
\item
  \textbf{A001532(11).} A001532(10), the only input from outside {[}6{]} in Section 4, is now confirmed by the recount {[}15{]}. The next NPN term needs A001532(11), which a recount at n = 11 would give with one extra counter.
\item
  \textbf{A second check of A109455(10).} A109455(10) is computed here by Proposition 8. A second derivation by Guillochon's grid formula would need, for each cycle type of S₁₀, the number of threshold functions on a product of grids, which no stored data yet provides.
\item
  \textbf{Where the asymptotic factor peaks.} The factor of Figure 2 rises through n = 10 and must eventually fall to 1. Bounds on the second-order term in {[}13, 14{]} that are explicit enough to locate its maximum would say how large n must be before the formula is a usable estimate.
\item
  \textbf{A meaning for A116986.} Proposition 7 shows A116986 is integral for a structural reason that uses only n ≤ 2. Whether its terms count anything is open.
\end{enumerate}

\section{Data and code}

The per-batch counts behind A000609(10) and A000617(10) are in release \texttt{n10-counts} (doi:10.5281/zenodo.25219070), and all 993,061,484 canonical threshold functions of nine variables with verified integer weights in release \texttt{n9-records} (doi:10.5281/zenodo.25219291), of \href{https://github.com/tejaswigowda/tlf-enum}{github.com/tejaswigowda/tlf-enum} {[}6{]}. The independent recount, its source and its per-item results are in release \texttt{n10-recount} of the same repository (doi:10.5281/zenodo.25218885) {[}15{]}. The run that computed A109455(10) by Proposition 8, with its per-item results, merged totals and shard logs, is release \texttt{n10-perm} (doi:10.5281/zenodo.25294779), made with the recount code at commit ce502c9. The script that computes every sequence in the family from A000609, A000617 and A001532, checks Propositions 1 to 7 against the published terms and evaluates the divisibility tests of Section 5 is family.py in the same repository (commit 25dd675). It runs in under a second, performs 36 checks, and exits with an error if any fails.

\bigskip
\textbf{Use of AI tools.} Claude (Anthropic) was used to help write and test the code of the recount and of family.py, to draft and check parts of the text and the proofs, and to prepare the tables and figures. The author checked every proof and every number and takes full responsibility for the content.

\end{document}